\documentclass[11pt,letterpaper]{article}
\usepackage[margin=1in]{geometry}
\usepackage[utf8]{inputenc}
\usepackage[T1]{fontenc}
\usepackage{natbib}
\usepackage[hidelinks,colorlinks=true,linkcolor=black,citecolor=blue,urlcolor=blue]{hyperref}
\usepackage{doi}
\usepackage{setspace}
\usepackage{xcolor}
\usepackage{titlesec}
\titleformat{\section}{\normalfont\large\bfseries}{\thesection}{1em}{}
\titlespacing*{\section}{0pt}{12pt}{6pt}
\title{Preserving Scientific Validity and Peer Review\\in the Earth and Space Sciences in the Era of AI}
\date{}

\begin{document}

\begin{titlepage}
\centering
\vspace*{0.2cm}
{\color{black!60}\rule{0.6\textwidth}{0.4pt}}\par
\vspace{0.55cm}
{\LARGE\bfseries Preserving Scientific Validity and Peer Review\\[0.25em] in the Earth and Space Sciences in the Era of AI\par}
\vspace{0.55cm}
{\color{black!60}\rule{0.6\textwidth}{0.4pt}}\par
\vspace{0.55cm}
{\large\itshape A white paper submitted to the National Academies Decadal Survey\\for Earth Science and Applications from Space (ESAS 2028--2037)\par}
\vspace{0.7cm}
{\large\bfseries Anna Kelbert\,\textsuperscript{1} \textperiodcentered\ Alberto Accomazzi\,\textsuperscript{1} \textperiodcentered\ the SciX Team\,\textsuperscript{1}\par}
\vspace{0.4cm}
{\small \textsuperscript{1}\,Science Explorer (SciX), Center for Astrophysics $|$ Harvard \& Smithsonian\par}
\vspace{0.2cm}
{\small Primary contact: Anna Kelbert, \href{mailto:anna.kelbert@cfa.harvard.edu}{anna.kelbert@cfa.harvard.edu}\par}
\vspace{0.2cm}
{\small\itshape Written with input from Anthropic Claude Fable 5.\par}
\vspace{0.65cm}
{\scshape\large Synopsis\par}
\vspace{0.35cm}
\begin{minipage}{0.92\textwidth}
\small
It has been aptly suggested by \citet{Csiszar2016} that pivotal moments in the history of peer review occurred when the public status of science was being renegotiated. Here, we argue that we are living through one such transition. Trust in the reliability of science is being tested by a crisis in reproducibility, driven by the big data revolution and the rapid influx of AI-generated research. Because generative AI is now producing content across every stage of the research lifecycle, including the mass drafting of manuscripts themselves, the traditional manuscript-focused publishing enterprise can no longer keep pace. Rather than attempting the futile task of eliminating generative AI from scholarly publications, our goal must be to create a resilient validation system that can scale alongside an AI-heavy future.

\medskip
To achieve this, we propose redefining scientific curation through citation-informed adequacy assessments and purpose-stratified track records. This new paradigm shifts the burden of peer review away from policing text and toward validating the evidentiary chain. By utilizing automated, curated infrastructure---such as the Science Explorer (SciX)---to maintain a knowledge graph of how claims trace back to declared evidence and datasets, we can systematically track the foundational integrity of a study. This approach delegates the verification of data pipelines to scalable infrastructure, freeing human peer reviewers to focus on what matters most: evaluating the meaning, appropriateness, and implications of the scientific claims. In this rapidly evolving landscape, enriching scientific infrastructure with robust traceability and adequacy layers is the most viable path to preserving the scientific enterprise in the Earth and space sciences.
\end{minipage}
\vfill
\end{titlepage}


\section*{Introduction}

The rapid advent of the modern AI tools that, like a genie out of a bottle, seem to know the answer to any question, makes it easy to lose our grounding on verified truth. It is easy to lose track of the fact that the core of scientific knowledge lies in the peer-reviewed and otherwise human-curated scientific literature, and that the AI is only as good as that background knowledge. The model inherits every gap and error in the scientific corpus, which then gets mixed in with verified knowledge and propagated into the knowledge ecosystem.

This crisis is especially acute in the Earth and environmental sciences, for two reasons. First, the discipline's claims resist statistical rescue. We do not have experimental control over the natural Earth and space processes that we set out to study, unlike, for example, biomedical research, in which a contested finding can in principle be re-run: new patients, new samples, new trials, with replication formalized through statistical inference across repeated draws. The numerical models built upon them cannot be verified or validated in the strict sense: because natural systems are never closed and model results are always non-unique, models of Earth systems can be confirmed only partially, and their primary value is heuristic \citep{Oreskes1994}. Second, the scale of the data and the computational complexity of the models place individual claims beyond unaided human verification. No referee can manually re-derive a conclusion drawn from petabytes of satellite observations processed through a coupled Earth-system model; verification is necessarily machine-mediated, which makes the trustworthiness of the machinery --- data pipelines, code, and now AI components --- inseparable from the trustworthiness of the science. The Earth sciences thus combine the weakest recourse to replication with the heaviest dependence on computational intermediaries --- precisely the configuration in which the traditional read-the-manuscript model of peer review certifies the least.

We don't know what the infrastructure of the future will look like nor the technologies at our disposal, but we know what they will need to leverage. Over the coming decade, the machine-verifiable stratum of scientific argument --- formal deduction, computational regeneration, internal consistency, corpus-relative novelty --- will grow substantially, and review infrastructure should be designed so that this verification bottoms out in deterministic, auditable substrates rather than in model judgment; human review can then concentrate on whether the right thing was verified, whether the premises are adequate to the declared purpose, and what the result means. An appropriate analogy would be that of software engineering, which successfully scaled code review to modern change volumes by certifying dependencies once, delegating correctness checks to continuous automated testing, and concentrating human judgment on the diff \citep{Rigby2013,Sadowski2018}. Here, we outline an extension of this conceptual review paradigm to scientific scholarship across the Earth and space sciences.

\section*{The peer-review system is in crisis today}

Scientific publishing began as a system of personal vouching. When Henry Oldenburg founded \textit{Philosophical Transactions} in 1665, the trustworthiness of what appeared in its pages rested on the judgment and reputation of a single well-connected individual, and subsequently on that of the learned society whose imprimatur the journal carried. Systematic external refereeing of the kind practiced today is a much later development; historians have shown that the authority conferred by peer review has a history considerably shorter and more complicated than most scientists assume \citep{Csiszar2016}. Refereeing became a near-universal and mandatory condition of publication only in the second half of the twentieth century, when the volume of submissions, the professionalization of the research workforce, and the accountability demands attached to public funding made personal vouching impossible \citep{Baldwin2017}. Peer review, in other words, was the scientific community's response to a crisis of scale.

The system that emerged is demonstrably imperfect, and its limitations are well quantified. Agreement between independent referees is low: a meta-analysis of 70 reliability coefficients drawn from 48 studies covering 19,443 manuscripts found a mean intraclass correlation of 0.34 and a mean Cohen's kappa of 0.17 \citep{Bornmann2010}. Review selects preferentially for positive findings; a meta analysis of psychology research shows that when the publication decision is made before results are known, the proportion of studies reporting support for their primary hypothesis falls from 96\% to 44\% \citep{Scheel2021}. Peer review is also poorly suited to detecting fabrication, since referees evaluate a narrative rather than the underlying data: more than 10,000 retractions were issued in 2023, driven substantially by sham papers and peer-review fraud, and the retraction rate has more than tripled over the past decade, exceeding 0.2\% of published articles by 2022 \citep{VanNoorden2023}. Finally, the process is expensive in the one resource the community cannot expand on demand: reviewers worldwide contributed over 100 million hours in 2020, equivalent to more than 15,000 person-years, with the U.S. share alone valued above \$1.5 billion \citep{Aczel2021}.

For the Earth and space sciences specifically, the most relevant evidence concerns computational verifiability rather than referee behavior. Applying a structured survey instrument to 360 of the 1,989 articles published in six hydrology and water resources journals in 2017, \citet{Stagge2019} were able to reproduce reported results for 1.6\% of tested articles, and estimated with 95\% confidence that between 0.6\% and 6.8\% of the full corpus could be reproduced; the identified bottlenecks were partial artifact availability (44\% of articles), absent directions for use (89\%), and artifacts that were complete but non-functional (5\%). Comparable assessments across the geosciences have reached similar conclusions, attributing failures principally to undocumented workflows and unavailable code \citep{Konkol2019,Reinecke2022}. While this finding does not necessarily invalidate the published results, it illustrates a critical validation gap. Peer review remains, for the present, the only mechanism with institutional standing to certify the validity of scientific claims, and it demonstrably improves the manuscripts that pass through it. But its warrant is narrower than the weight now placed on it.

Reform efforts fall into several families, most of which the Earth and space science community has already begun. Registered reports decouple the publication decision from the results \citep{ChambersTzavella2022}. Transparent and open review publishes referee reports alongside accepted papers. Preprint servers separate dissemination from certification, and post-publication commentary platforms extend evaluation past acceptance. Most consequentially for this community, artifact-level requirements have shifted the object of review from the narrative toward the underlying data and code: the AGU-convened Enabling FAIR Data project aligned more than 100 repositories, societies, infrastructures, and publishers behind a commitment statement under which most Earth science journals no longer accept separate data supplements and instead require deposition in FAIR-compliant repositories \citep[see also \citealp{Gil2016}]{Stall2019}. Machine-assisted integrity screening --- image forensics, statistical consistency checking, and paper-mill detection --- has become standard at major publishers.

Each of these reforms shares an underlying premise: that the volume of material requiring expert scrutiny, while large, remains commensurable with the expert attention available to scrutinize it. That premise is what the current generation of AI-assisted research now calls into question \citep{Andersen2026}.

\section*{Curate provenance of evidence, not provenance of prose}

Scientific texts published at reputable journals and subjected to rigorous peer review still form the basis of modern scientific scholarship. These works are increasingly based on claims whose development and validation has been outsourced to AI agents, and many papers are being fully or partially written by AI scientists, irrespective of their stated authorship. In this environment, the proposition that human editors, reviewers and curators can filter out biases, errors and inaccuracies introduced by generative AI will no longer be viable in the years ahead. A systematic analysis of 1.1 million papers and preprints found steadily increasing LLM-modified content, reaching up to 22\% in computer science and up to 9\% in the Nature portfolio by late 2024 \citep{Liang2025}, and an excess-vocabulary analysis of 15 million PubMed abstracts put the lower bound at 13.5\% of 2024 abstracts, reaching 40\% in some subcorpora \citep{Kobak2025}. Independently, a large-scale study of over 2.1M preprints, 28K peer review reports, and 246M online accesses to scientific documents found LLM use in as many as 23.7--89.3\% documents depending on scientific field and author background \citep{Kusumegi2025}. As far as detectability goes, recursive paraphrasing collapses even watermark-based detection from 99.8\% to 9.7\% true-positive rate at 1\% false positives \citep{Sadasivan2023}, and detectors carry documented bias, flagging non-native English writers disproportionately \citep{Liang2023}. While these challenges can be partially circumvented \citep[see, for example,][]{Krishna2023}, a curation criterion of ``no generative AI touched this text'' is unenforceable in principle and already false for a substantial fraction of legitimate science.

AI involvement in generating scientific text cannot be policed, which is why the certifiable object must move from the manuscript to its evidentiary chain --- linked datasets in certified repositories, versioned code, instrument and processing metadata, with persistent identifiers connecting all of it. The Earth sciences are unusually well positioned here because the infrastructure predates the crisis: indeed, the Enabling FAIR Data commitment aligned over 100 repositories, societies, and publishers, and most Earth-science journals now require deposition in FAIR-compliant repositories \citep{Stall2019}. Where laboratory sciences could aspire to binary validation through replication, this discipline established three decades ago that verification and validation of numerical models of natural systems is impossible in the strict sense: because natural systems are never closed and model results are non-unique, models can only be confirmed partially and evaluated in relative terms \citep{Oreskes1994}. The philosophy of science has since formalized the operative standard as adequacy-for-purpose: models are assessed with respect to their fitness for particular purposes rather than against an ideal of complete representational accuracy \citep{Parker2020}. What the AI transition demands is the extension of this standard from models to the scholarly record itself --- claims certified not as ``true,'' but as traceable to declared evidence and adequate for declared purposes, with curated infrastructure maintaining that record at a scale no individual reader can. A curated index like SciX sits at exactly the right layer for this: it does not certify truth, but it can certify traceability --- which papers link to resolvable data and code, which have been retracted or corrected, and how corrections propagate through citation chains.

One structural constraint governs the design. Generating plausible manuscripts now costs almost nothing; verification still routes through data, computation, and expert attention. Any curation scheme whose per-item cost is human review therefore cannot scale against AI-assisted production volumes. The proposal below is constructed so that its validation signal strengthens with literature growth rather than being overwhelmed by it.

\section*{From curated index to validation infrastructure}

We argue that the appropriate response to these challenges is not text-level gatekeeping but an extension of curated scholarly infrastructure from indexing to validation support: maintaining, at corpus scale, the machine-actionable record of what each claim rests on (traceability) and what each research artifact has been shown to be good for (adequacy). The Earth and space sciences possess a uniquely suitable foundation for this in the NASA-funded Science Explorer (SciX), an extension of the Astrophysics Data System (ADS). Adoption of the ADS by the global astronomy community has been responsible for a productivity increase estimated as equivalent to the research output of a G7 country \citep{Kurtz2005}. SciX extends ADS to include heliophysics, planetary science, Earth science, and the biological and physical sciences. SciX manages over 36 million records, including 18 million full-text documents of which 8.3 million constitute the Earth science collection, with curated links to datasets and software. Critically, SciX already treats datasets, software, and funded awards as indexed records alongside papers, supported by publisher agreements that guarantee version-of-record authority and by domain-adapted language models \citep[astroBERT and INDUS;][]{Grezes2024,Bhattacharjee2024} that perform entity recognition and metadata enrichment at scale.

\textbf{A typed resource graph.} We propose that this infrastructure evolve into a typed knowledge graph in which all research artifacts --- papers, datasets, software, instruments, and assessment documents --- hold equal standing (persistent identification, versioning, linkage, capacity to carry assessments) while retaining type-specific semantics. The precedent is established: the extension of the FAIR principles to research software required exactly this recognition, that software's executability, composite nature, and continuous evolution demand revised principles rather than uniform treatment \citep{ChueHong2022,Barker2022}. Provenance schemas, adequacy semantics, and correction lifecycles (errata and retraction for papers; versioned supersession for data; dependency-pinned expiry for software) must likewise be type-specific by design.

\textbf{The traceability layer.} As \citet{BuckheitDonoho1995} observed, an article about a computational result is advertising; the scholarship is the full environment of code and data that produced it. Named entity recognition and linking (NERL) applied to full-text holdings can systematically reconstruct these connections --- identifying dataset and software mentions, disambiguating them against disciplinary repositories, and assembling a resource graph linking claims to their evidentiary substrate. Prototype work demonstrates that current LLMs with structured prompting can additionally extract conceptual workflows --- claims, data sources, methodological steps, and validation criteria --- from traditional papers in minutes, including legacy literature never authored with reproducibility infrastructure in mind, and that for a subset of FAIR-compliant papers these can be elevated to curator-verified executable workflows following the model of the Heliophysics Digital Resource Library \citep{Ringuette2024}. Unlike proposals requiring wholesale reform of authoring practices \citep{Gil2016,Goodman2021,Caprarelli2023}, this approach works retroactively on the existing corpus, with structured NERL output constraining generative components to mitigate hallucination. Going forward, we suggest that publishers should require a focused subsection intended for the consumption by AI-based aggregator tools that formalizes the key claims and their provenance, for streamlined embedding of the paper into a typed resource graph.

\textbf{The adequacy layer.} Traceability records where a claim came from; adequacy concerns what an artifact can be relied upon for. The Earth sciences already produce formal adequacy documentation --- algorithm theoretical basis documents, calibration/validation reports, and standardized data maturity assessments such as the WMO Stewardship Maturity Matrix for Climate Data \citep{Dunn2021} --- but these artifacts remain disconnected from the literature that depends on them. A curated graph database can (i) ingest them as first-class, identifier-bearing records linked to the products they assess; (ii) extract declared purpose and scope conditions from papers and product documentation as structured metadata, a direct extension of existing NERL pipelines; and (iii) classify the purpose and outcome of downstream reuse from citation context, extending demonstrated citation-intent classification technology \citep{Nicholson2021} with domain-specific purpose categories. Together these yield purpose-stratified track records for data products and software --- and enable automated flagging of purpose mismatch, where an artifact's declared scope and a citing paper's use of it disagree. Notably, this validation record strengthens as literature volume grows, because denser reuse produces a richer adequacy signal --- the rare curation strategy for which AI-scale publication is an asset rather than an adversary.

\section*{What's needed: curated record of scientific validity}

An index cannot perform adequacy judgments, which remain contextual and belong to the scientific community. But adequacy leaves traces --- documents, declarations, and patterns of use --- and traces can be captured, structured, and served at corpus scale. We propose four capabilities, in increasing order of ambition.

\textbf{1. Adequacy artifacts as first-class records.} The Earth and space science community is actively working toward the routine production of formal fitness-for-use documentation. While currently an emerging goal rather than a ubiquitous practice, critical artifacts like algorithm theoretical basis documents, calibration/validation reports, and standardized maturity assessments already exist for key datasets. Documents such as the WMO Stewardship Maturity Matrix for Climate Data provide standardized stewardship assessments, and maturity-assessed datasets are catalogued so that users can incorporate the assessments into their decisions. However, they circulate as gray literature, disconnected from the papers and data products they evaluate. The first capability is therefore ingestion: assign persistent identifiers to these documents and link them, as first-class records, to the artifacts they assess. Adequacy documentation becomes resolvable from any paper or dataset that depends on it.

\textbf{2. Declared purpose and scope as structured metadata.} Papers and data-product documentation state intended scope in prose: valid under these conditions, at this resolution, not suitable for that application. Extracting these statements is a named-entity and relation-extraction problem --- entity types for purpose, scope condition, and stated limitation, with relations tying claims to the evidence and scope under which they are asserted. This converts the adequacy relation's first two elements, artifact and purpose, into indexable structure.

\textbf{3. Revealed adequacy from citation context.} Declared scope is the producer's view; adequacy is also demonstrated empirically, by what happens when others reuse a product. Citation-intent classification is proven at scale: an existing deep-learning system classifies citation statements as supporting, contrasting, or mentioning, and has processed over 25 million full-text articles into more than 880 million classified statements \citep{Nicholson2021}. The proposed extension is domain-specific: classify not only the polarity of each reuse but its purpose. A data product then accumulates a purpose-stratified track record --- reused $N$ times for regional drought characterization with supporting outcomes, $M$ times for trend estimation with reported discrepancies --- an adequacy record assembled from evidence rather than editorial fiat, updated continuously as the literature grows.

\textbf{4. Purpose-mismatch detection.} Capabilities 2 and 3 compose into a service no current infrastructure provides: automated flagging of cases where an artifact's declared scope and a citing paper's purpose of use disagree. The failure mode is familiar --- reanalysis products carry explicit cautions against certain trend applications yet are cited as evidence for precisely those \citep[e.g.,][]{Bengtsson2004}. No human curator can police purpose drift across millions of citations; a structured graph can at least surface it at the point of search and discovery.

The division of labor is deliberate: the infrastructure maintains the adequacy record; scientific communities make the adequacy judgments. The failure of the current system is not that scientists cannot judge fitness-for-use, but that the evidence for the judgment is scattered across gray literature, supplementary materials, and citation contexts that no one can read at scale. Under this design, discovery itself changes character: a query ceases to be ``papers about X'' and becomes ``data records with an assessed adequacy history for purpose Y, with track record attached.'' Because capabilities 3 and 4 densify as reuse accumulates, this is a curation strategy for which AI-scale publication volume is an asset rather than an adversary.

\section*{Resources required for scalability}

Five investments distinguish this program from routine index operations. (i) \textit{Annotated corpora and domain-adapted models}: purpose- and scope-extraction is tractable but unsolved; it requires expert-annotated gold-standard corpora, measured inter-annotator agreement, and fine-tuned domain language models, with published accuracy benchmarks before any output is surfaced to users. (ii) \textit{Full-text mining rights}: citation-context classification operates on full text, not metadata, making publisher agreements that permit text and data mining a load-bearing resource rather than an administrative detail. (iii) \textit{Partnerships with assessment producers}: ingestion of calibration/validation reports and maturity assessments requires formal collaboration with the mission teams, data facilities, and international bodies that produce them, including agreement on identifier assignment for documents never designed to be cited. (iv) \textit{Professional curation capacity}: machine extraction must be paired with curatorial review, both to correct errors and to maintain the community trust on which the entire enterprise depends; curation staffing scales sublinearly with corpus size only if the ML pipelines are institutionally maintained rather than grant-episodic. (v) \textit{Sustained operational funding}: an adequacy record that lapses is worse than none, because stale assessments mislead; this is infrastructure in the same sense as a data archive, and requires the same continuity of support. The marginal cost of these investments, layered on an existing trusted index, is small relative to the alternative: a literature whose volume has outrun every human mechanism for establishing what within it can be relied upon.

\section*{Conclusion and Recommendations for the 2028--2037 Decade}

The next decade of Earth and space sciences will be defined by an unprecedented confluence: a massive influx of complex, high-resolution data from next-generation observing systems, coupled with the ubiquitous integration of generative AI into the research lifecycle. In this new era, treating the written manuscript as the sole, certifiable object of scientific truth is a liability. Defending the scientific record by attempting to filter out AI-generated prose is not only technologically unfeasible; it fundamentally misdiagnoses the vulnerability of modern Earth science.

The true currency of our discipline is not the narrative, but the evidentiary chain. Because our Earth system models cannot be strictly validated, and because our datasets are too massive for manual verification, our confidence in scientific claims must rest on traceable provenance and proven adequacy-for-purpose.

As the Decadal Survey outlines the strategic priorities for 2028--2037, we urge the committee to recognize that scientific infrastructure must extend beyond satellites, sensors, and data archives to include the curation systems that maintain the integrity of our knowledge ecosystem. Investing billions in Earth observation missions yields diminished returns if the scientific literature built upon them cannot be systematically trusted or verified.

To preserve the scientific enterprise in the face of these intersecting revolutions, we recommend the Decadal Survey formally endorse the following strategic priorities:

\textbf{1. Shift the Paradigm of Peer Review:} Mandate a transition toward validation infrastructures that prioritize machine-actionable traceability (linking claims to data/code) and adequacy (fitness-for-use) over traditional text-level gatekeeping.

\textbf{2. Elevate and Expand Curated Indices:} Provide sustained, operational funding to evolve existing assets like NASA's SciX into dynamic, typed knowledge graphs. These systems must be resourced to ingest adequacy artifacts, extract structured metadata, and surface purpose-mismatch at the point of discovery.

\textbf{3. Treat Curation as Critical Infrastructure:} Recognize that continuous, AI-assisted curation of the scientific record requires dedicated institutional support, full-text mining agreements, and collaborative partnerships with mission teams, rather than episodic grant funding.

By scaling our validation mechanisms to match our data production and AI utilization, we can ensure that the Earth and space sciences remain anchored in verifiable, trustworthy evidence for the decade to come.

\clearpage
\bibliography{references}

\end{document}